\documentclass[a4paper,twoside]{article}
\usepackage[T1]{fontenc}
\usepackage{lmodern}
\usepackage{mathptmx}
\usepackage{amsmath,booktabs,fancyhdr,graphicx,multicol,tabularx,xcolor}
\usepackage[compress,nospace]{cite}
\usepackage{CPL-2023}
\usepackage{needspace}

\newcommand{\invdestitle}{InvDesTool: A Toolkit for Inverse Design of Inorganic Crystals}
\hypersetup{pdftitle={\invdestitle},pdfauthor={Xin-De Wang, Ze-Feng Gao, and Zhong-Yi Lu}}
\renewcommand{\arraystretch}{1.13}

\begin{document}
\begin{center}
{\large\bfseries \invdestitle\par}
\vspace{4mm}
{\normalsize
Xin-De Wang\textsuperscript{1,2\textdagger},
Ze-Feng Gao\textsuperscript{1,2\textdagger*}, and Zhong-Yi Lu\textsuperscript{1,2*}\par}
\vspace{2mm}
{\small
\textsuperscript{1}School of Physics and Key Laboratory of Quantum State Construction and Manipulation
(Ministry of Education),\\
Renmin University of China, Beijing 100872, China\par
\textsuperscript{2}AI-Driven Quantum Materials Research Center, School of Physics, Renmin University of China, Beijing 100872, China\par}
\end{center}
\footnotetext[2]{These authors contributed equally to this work.}
\footnotetext[1]{Corresponding authors. Contact Ze-Feng Gao at
\href{mailto:zfgao@ruc.edu.cn}{zfgao@ruc.edu.cn} or Zhong-Yi Lu at
\href{mailto:zlu@ruc.edu.cn}{zlu@ruc.edu.cn}.}

{\small\narrower
Pretrained crystal generators provide several routes to inorganic structure design, but differences in their inputs, dependencies, and output formats complicate studies that use more than one model. We present InvDesTool, an open-source Python toolkit for composition-based crystal structure prediction and de novo generation. It validates user-defined cases, allocates a candidate budget, and dispatches sampling to the configured backend environment. The toolkit links exported structures and unsuccessful attempts to the original inputs and effective sampling settings. In a Ti$_2$O$_4$ study, all three generators recover rutile and DiffCSP also recovers anatase. In de novo generation, DiffCSP and CrystalFlow each export 32 structures from a shared dataset with three specified cell sizes. A pressure-conditioned SiO$_2$ example yields smaller cell volumes per atom at a target pressure of 50~GPa than at 0~GPa.\par}

\begin{multicols}{2}
\raggedcolumns
\section{Introduction}

Machine-learning models for generating inorganic crystals have advanced rapidly, expanding the range of problems that can be addressed through generative design. For example, DiffCSP jointly generates lattice parameters and atomic coordinates for a specified composition,\ucite{diffcsp} while CrystalFlow uses conditional flow matching for both composition-based crystal structure prediction and de novo generation.\ucite{crystalflow} CrystaLLM generates structures by modeling crystallographic information files as text,\ucite{crystallm} and CrystalFormer incorporates space-group symmetry into an autoregressive transformer.\ucite{crystalformer} The original MatterGen study demonstrated generation conditioned on chemical, structural, and physical property targets.\ucite{mattergen} These developments provide several ways to propose candidate crystals, from searching for structures at a fixed composition to designing materials under specified constraints.

As the range of crystal generators grows, using several of them in the same study remains difficult. Models often require different software environments and represent their inputs and outputs differently. A researcher investigating the same composition or design target with several models may therefore have to prepare a separate workflow for each one. This extra work makes it harder to use multiple generators in routine materials research and to compare the structures they produce under consistent conditions.

To address these barriers, we developed InvDesTool, an open-source Python toolkit for the inverse design of inorganic crystals. It provides a common interface for composition-based crystal structure prediction, de novo generation, and generation under specified physical or property constraints. It also provides entry points for selected upstream inverse-design workflows. Researchers can define a set of inputs and a candidate budget once and submit the same request to multiple models that accept those inputs. This gives students and theoretical researchers who are new to AI-based design a way to get started with a familiar input, such as a chemical composition. InvDesTool runs each model in its configured software environment, exports complete structures as CIF files, and records the sampling settings and outcome of every attempt.

In this article, we describe the architecture of InvDesTool and show how to use its Python and command-line interfaces. We use three pretrained models to recover rutile and anatase from a fixed TiO$_2$ composition, DiffCSP and CrystalFlow to generate candidate libraries at prescribed cell sizes, and Cond-CDVAE to examine how the specified pressure affects the volumes of generated SiO$_2$ structures.

\section{Software Architecture}

\subsection{Requests and model contracts}

\begin{figure*}[t]
\centering
\includegraphics[width=\linewidth]{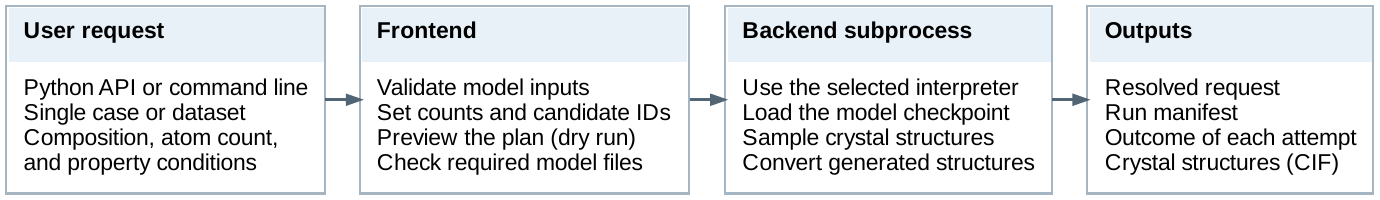}\par\smallskip
\refstepcounter{figure}\label{fig:architecture}
\raggedright\footnotesize\textbf{Fig.~\thefigure.} InvDesTool execution path. A dry run returns the resolved plan before the backend starts. For generation, the adapter runs in the selected interpreter, and the attempt records preserve the outcomes of the original sampling budget.
\end{figure*}

InvDesTool records each sampling attempt (Fig.~\ref{fig:architecture}). The Python and command-line interfaces share a model registry. As of 17 December 2026, InvDesTool 0.3.1 provided a common generation interface for 49 model families with 93 configurations, comprising 37 for CSP and 56 for DNG (Table~\ref{tab:model-families}). Each configuration specifies a task and model variant. Its card specifies the accepted inputs and units, sampling options, upstream source, checkpoint files, and runtime.

\begin{table*}[tp]
\fontsize{8}{8.8}\selectfont
\setlength{\tabcolsep}{4pt}
\renewcommand{\arraystretch}{0.89}
\refstepcounter{table}\label{tab:model-families}
\noindent\textbf{Table~\thetable.} Crystal generators (above the divider) and inverse-design workflows (below the divider) available through InvDesTool.\par\smallskip
\noindent\begin{tabularx}{\linewidth}{@{}l l c >{\raggedright\arraybackslash}X c@{}}
\toprule
Project & Method or task & Entries (CSP/DNG) & Request or workflow input & Runtime \\
\midrule
Chemeleon\ucite{chemeleon} & Diffusion & 2/2 & Composition or atom count & M \\
Con-CDVAE\ucite{concdvae} & Conditional diffusion VAE & 3/3 & Composition or atom count, with properties & L \\
Cond-CDVAE\ucite{condcdvae} & Conditional diffusion VAE & 2/0 & Composition and pressure & L \\
CrysBFN\ucite{crysbfn} & Bayesian flow & 1/0 & Composition & L \\
CrystalDiT\ucite{crystaldit} & Diffusion transformer & 0/1 & Unconditional & M \\
CrystalFlow\ucite{crystalflow} & Flow matching & 1/1 & Composition or atom count & L \\
CrystalFlow + TFMat\ucite{tfmat} & Text-conditioned CSP & 1/0 & Composition and material ID & E \\
CrystalFormer\ucite{crystalformer,crystalformercsp} & Autoregressive transformer & 1/0 & Composition & M$^{*}$ \\
Crystalite\ucite{crystalite} & Diffusion transformer & 2/0 & Composition & M \\
CrystaLLM\ucite{crystallm} & Autoregressive language model & 1/0 & Composition & L \\
DAO-G\ucite{dao} & Diffusion & 6/0 & Composition & L \\
DiffCSP\ucite{diffcsp} & Equivariant diffusion & 2/3 & Composition or atom count & L \\
EquiCSP\ucite{equicsp} & Equivariant diffusion & 2/0 & Composition & L \\
GemsDiff\ucite{gemsdiff} & Diffusion & 1/0 & Composition & L \\
InvDesFlow-AL\ucite{invdesflowal} & CSP and DNG & 3/1 & Composition or atom count & L \\
Mat2Seq\ucite{mat2seq} & Autoregressive language model & 1/0 & Composition & L \\
MatterGen\ucite{mattergen} & Diffusion & 0/9 & Atom count & M \\
MatterGen + CrystalREPA\ucite{crystalrepa} & DNG & 0/1 & Candidate count & E \\
OMatG\ucite{omatg} & Stochastic interpolants & 1/11 & Composition or atom count & M \\
Orbitol\ucite{orbitol} & Space-group-constrained DNG & 0/1 & Candidate count & E \\
PLaID++\ucite{plaidpp} & DNG and property conditioning & 0/1 & Candidate count & E \\
uFlowCSP\ucite{uflowcsp} & Mean flow & 1/0 & Composition & L \\
Uni-3DAR\ucite{uni3dar} & Autoregressive transformer & 1/0 & Composition & M \\
\href{https://github.com/jiaor17/DiffCSP-PP}{DiffCSP++}\ucite{diffpp} & Symmetry templates & 0/1 & Candidate count & E \\
\href{https://huggingface.co/unigenx/UniGenX}{UniGenX}\ucite{unigenx} & Autoregressive diffusion & 1/0 & Composition & E \\
\href{https://zenodo.org/records/14948252}{CrystalGRW}\ucite{crystalgrw} & Random walk & 0/1 & Candidate count & E \\
\href{https://github.com/rees-c/sgequidiff}{SGEquiDiff}\ucite{sgequidiff} & Equivariant diffusion & 0/1 & Candidate count & E \\
\href{https://github.com/omri1348/SGFM}{SGFM}\ucite{sgfm} & Symmetry templates & 0/1 & Candidate count & E \\
\href{https://huggingface.co/gf-gonzalez/OPAL-CSP}{OPAL-CSP}\ucite{opal} & Structure prediction & 1/0 & Composition & E \\
\href{https://huggingface.co/CrystalReasoner/Qwen2.5-3B-CrysReas}{CrystalReasoner}\ucite{reasoner} & Language model & 1/0 & Composition & E \\
\href{https://github.com/andrey-okhotin/miad}{MiAD}\ucite{miad} & Crystal generation & 0/1 & Candidate count & E \\
\href{https://huggingface.co/c-bone/CrystaLLM-pi_mp_20_base}{CrystaLLM-$\pi$}\ucite{crystalpi} & Autoregressive sampling & 1/1 & Composition or candidate count & E \\
\href{https://huggingface.co/LearningMatter/AtomisticLanguageModels}{ALM}\ucite{alm} & Atomistic language model & 0/1 & Candidate count & E \\
\href{https://huggingface.co/SymmetryAdvantage/WyFormer-LeMat}{WyFormer}\ucite{wyformer} & Wyckoff sites & 0/1 & Candidate count & E \\
\href{https://huggingface.co/Zatom-AI/Zatom-1}{Zatom-1}\ucite{zatomone} & Atomistic generation & 0/1 & Candidate count & E \\
\href{https://huggingface.co/Zatom-AI/Zatom-2}{Zatom-2}\ucite{zatomtwo} & Atomistic generation & 0/1 & Candidate count & E \\
\href{https://huggingface.co/m3rg-iitd/llamat-2-cif}{LLaMat-2-CIF}\ucite{llamat} & CIF generation & 0/1 & Candidate count & E \\
\href{https://huggingface.co/m3rg-iitd/llamat-3-cif}{LLaMat-3-CIF}\ucite{llamat} & CIF generation & 0/1 & Candidate count & E \\
\href{https://huggingface.co/paprakash/OMatGRPO}{OMatGRPO}\ucite{omatgrpo} & Crystal generation & 0/1 & Candidate count & E \\
\href{https://huggingface.co/truptimohanty/CrysText}{CrysText}\ucite{crystext} & Text-conditioned CSP & 1/0 & Composition and space group & E \\
\href{https://huggingface.co/xiaohang07/MatterGPT}{MatterGPT}\ucite{mattergpt} & Text generation & 0/1 & Candidate count and preset property targets & E \\
\href{https://huggingface.co/datasets/liun-online/Crys_JEPA}{Crys-JEPA}\ucite{crysjepa} & Crystal generation & 0/1 & Candidate count & E \\
\href{https://github.com/SouravMal/DiffCrysGen}{DiffCrysGen}\ucite{diffcrysgen} & Diffusion & 0/1 & Candidate count & E \\
\href{https://github.com/nmdl-mizo/mattergen-e-}{MatterGen-E}\ucite{mattergene} & Crystal generation & 0/1 & Candidate count & E \\
\href{https://huggingface.co/chaitjo/all-atom-diffusion-transformer}{ADiT}\ucite{adit} & All-atom diffusion & 0/1 & Candidate count & E \\
\href{https://huggingface.co/dnllvy/symmcd}{SymmCD}\ucite{symmcd} & Symmetry-aware generation & 0/1 & Candidate count & E \\
\href{https://github.com/Adhithyan8/essflow}{FlowMM}\ucite{flowmm} & Flow matching & 0/1 & Candidate count & E \\
Chemeleon2\ucite{chemeleon2} & Latent diffusion & 0/1 & Candidate count & E \\
MatInvent\ucite{matinvent} & Generation & 0/1 & Candidate count & E \\
\midrule
Chemeleon2\ucite{chemeleon2} & DNG and reward-guided optimization & --- & Atom-count distribution or reward configuration & U \\
CrystalFormer-RL\ucite{crystalformerrl} & Reward-guided CSP and DNG & --- & Energy-based reward & U \\
InvDesFlow\ucite{invdesflow} & Crystal generation and property screening & --- & Atom-count distribution and candidate budget & U \\
MatAgent\ucite{matagent} & Iterative composition and structure design & --- & Starting compositions and target property & U \\
\texttt{matgen-BO}\ucite{matgenbo} & Surrogate-guided optimization & --- & Closed-loop configuration & U \\
MatInvent\ucite{matinvent} & Property-guided optimization & --- & Single- or multi-property rewards & U \\
OMatG-IRL\ucite{omatgirl} & Reward-guided CSP and DNG & --- & Generation and reinforcement-learning configurations & U \\
\bottomrule
\end{tabularx}\par\smallskip
\noindent The CSP/DNG column gives the numbers of configurations registered for crystal structure prediction (CSP) and de novo generation (DNG), in that order. A dash marks a workflow outside this count. Chemeleon2 and MatInvent also provide generation entries above the divider.\par
\noindent L and M indicate the recommended \texttt{legacy-cu121} and \texttt{modern-cu126} profiles.
CrystalFormer (M$^{*}$) uses JAX and Haiku. E denotes a user-managed environment with a model-specific dependency list. U indicates an upstream workflow.\par
\noindent Depending on the variant, Con-CDVAE accepts conditions on formation energy, band gap, energy above the convex hull, space group, and crystal system.
MatterGen's nine configurations use base or property-fine-tuned weights and accept a target atom count for DNG.
The six DAO-G configurations include variants with and without DAO-P energy guidance.

\end{table*}

CSP requests specify exact integer element counts. For example, TiO$_2$ denotes the chemical composition in the discussion below, while the Ti$_2$O$_4$ request supplies two Ti and four O atoms to the backend. DNG inputs depend on the configuration. Some checkpoints accept a target number of atoms per cell, while unconditional configurations draw their composition and cell size during sampling. Where property conditions are supported, the model card defines the accepted fields and units. The planner checks the inputs and sampling parameter overrides against the selected configuration.

The dataset interface distinguishes the candidate budget from the number of candidates processed together. Each case may specify a count. A case with an omitted count takes the largest count explicitly given in that dataset. When every case omits its count, the run-level value applies. The batch size caps the number of candidates sent to the sampler at one time. A dry run previews the sampling plan before launching the sampler. It returns the resolved candidate count and the identifiers of the planned candidates for each case.

\subsection{Upstream generators and inverse-design workflows}

InvDesTool provides upstream entries for generators with released weights and for workflows that use property evaluations to screen candidates or guide subsequent generation (Table~\ref{tab:model-families}).
The configuration counts cover individual generation requests. The dataset interface is available for the 62 core configurations. The remaining 31 configurations use model-specific adapters listed by \texttt{invdestool extensions}. These adapters accept local weight directories and use the current Python interpreter or one specified with \texttt{--python}. InvDesTool supplies dependency lists for these adapters and groups them into eight candidate environments based on package compatibility. WyFormer and MatterGPT return Wyckoff and SLICES representations, respectively, which require decoding before CIF export.
The \texttt{upstream-run} command launches the chosen entry in its own Python environment and records the command and its exit status.
Users provide the upstream checkout and its required assets. Each entry uses upstream input and output formats.
InvDesFlow combines crystal generation with predictions of formation energy and superconducting critical temperature.\ucite{invdesflow}
For MatAgent, users can supply an OpenAI-compatible base URL and select the environment variable that holds the API key.

\subsection{Backend execution and resources}

The frontend uses only the Python standard library. Users can inspect model cards, validate inputs, and perform dry runs before installing PyTorch, CUDA, or model assets. For generation, InvDesTool checks the model and source files, then starts a subprocess using the configured backend interpreter. The adapter passes the validated request to the upstream sampler and converts the returned geometry to a common representation.

The subprocess keeps backend imports and environment settings local to the selected interpreter. The supplied legacy and modern recipes use different PyTorch builds and pin \texttt{pytorch\_lightning} to versions 1.9 and 2.6, respectively. CrystalFormer uses JAX and Haiku in its subprocess. Users can select an existing interpreter for each model, choose the GPU for a run, and request supported downloads. Shared assets can be reused across configurations.

\subsection{Outputs and traceability}

\medskip
\noindent\begin{minipage}{\linewidth}
\small
\refstepcounter{table}\label{tab:records}
\noindent\textbf{Table~\thetable.} Records that connect input cases, sampling settings, and candidate outputs.\par\smallskip
\centering
\begin{tabular}{@{}lp{0.55\linewidth}@{}}
\toprule
Output & Contents \\
\midrule
\texttt{request.json} & Resolved request and attempt plan \\
\texttt{manifest.json} & Model, software version, sampling settings, and asset hashes \\
\texttt{attempts.json} & Per-candidate status and geometry or failure details \\
\texttt{samples.json} & Candidate records grouped by case for dataset runs \\
\texttt{cifs/} & Structures exported by default for successful conversions \\
\bottomrule
\end{tabular}
\end{minipage}\par\medskip
InvDesTool saves requests, manifests, attempt records, and structures (Table~\ref{tab:records}). Attempt records associate each scheduled candidate with its input case and outcome. Unsuccessful attempts occupy positions in the original budget, allowing a subsequent analysis to report the denominator alongside the structures that were successfully exported. For a dataset run, a sample-level record also groups candidates and CIF paths by case. Candidate identifiers are interpreted within a run. When combining results across models, the run or model identifier and the candidate identifier together identify a record.

Repeating a calculation requires the relevant checkpoint and source, a compatible runtime, and the effective sampling settings. A run seed identifies the invocation. Individual model families implement different samplers and can consume randomness differently. Recording the seed and batch size allows the setup to be reconstructed within each configuration. Cross-model runs share the requested task and budget while retaining each sampler's execution settings.

\section{Using and Verifying the Toolkit}

The frontend is installed with \texttt{pip install InvDesTool}. The example below constructs the CSP case used in the following section and previews it for two configurations. The model identifier is the only argument that changes between plans.

\begin{samepage}
\begin{footnotesize}
\begin{verbatim}
import invdestool as idt

cases = [{"id": "tio2",
          "composition": "Ti2O4",
          "num_samples": 40}]
for model in ("crystalite_mp20", "diffcsp"):
    plan = idt.run(model, cases, batch_size=8,
                   seed=1020, dry_run=True)
    print(plan["sample_num_samples"],
          plan["planned_batches"])
\end{verbatim}
\end{footnotesize}
\end{samepage}

With InvDesTool, each call resolves to 40 candidates for \texttt{tio2} in five batches. The same case definition is also accepted by \texttt{crysbfn\_mp20}. The composition and budget can be stored in a JSON dataset and reused for all three runs. For generation, the user configures the source, checkpoint, and interpreter and passes a GPU and a distinct output directory. The attempt record then provides the order and the path of each exported CIF. A separate polymorph analysis can join its phase assignments to the same candidate identifiers.

The command-line interface can preview that same dataset. Given a file named \texttt{tio2.json} containing the case above, the following commands inspect the configured DiffCSP files and preview the request.

\begin{footnotesize}
\begin{verbatim}
invdestool doctor diffcsp --verify-hashes
invdestool run diffcsp tio2.json --batch-size 8 \
  --seed 1020 --dry-run
\end{verbatim}
\end{footnotesize}

The file check and the preview answer different questions. The file check reports whether the configured source and model assets exist and verifies files with registered checksums. The preview checks whether the selected model accepts the dataset and resolves the number of attempts. A prepared calculation requires both an accepted request and a model runtime with the required assets. If collaborators use different local paths, they can share the same dataset and run arguments and each configure the corresponding backend interpreter and assets on their own machine.

The installed package includes \texttt{invdestool-demo}, a three-case CSP dataset with reference structures from JARVIS-DFT\ucite{jarvis}. It provides inputs for checking the planning interface and, with a configured backend, for exercising the built-in structure matching and inspecting the corresponding match-rate records.

We verified InvDesTool by installing the wheel in an isolated environment and running the planning examples from outside the source directory. We checked each allocation against its individual attempt records. InvDesTool passed 57 CPU tests covering input validation, dataset planning, retention of attempt records after runtime failure, and asset handling. Download tests use controlled responses to check interrupted and resumed transfers, file verification, and reuse of cached assets. The computational applications below exercise backend inference.

\section{Computational Applications}\label{sec:applications}

\subsection{Recovery of TiO$_2$ polymorphs}

Using InvDesTool, we submitted the same Ti$_2$O$_4$ case to the MP-20 configurations of Crystalite, DiffCSP, and CrysBFN.\ucite{crystalite,diffcsp,crysbfn} Each model received a budget of 40 candidates, a batch size of eight, and the run seed \texttt{1020}. We retained the default sampling settings of each configuration. The run records specify 400 steps for Crystalite, a step-size parameter of $10^{-5}$ for DiffCSP, and 10 sampling steps with the \texttt{end\_back} strategy for CrysBFN. For the RTX~5090 runs, we configured all three backend interpreters with a CUDA~12.8 build of PyTorch~2.7.1. All three runs exported 40 CIFs, so the analysis covers all 120 scheduled attempts. We analyzed the as-generated geometries.

The reference structures were taken from the MP-20 dataset, which uses entries from the Materials Project.\ucite{cdvae,materialsproject} We used primitive rutile \texttt{mp-2657} (space group No.~136, training split) and primitive anatase \texttt{mp-390} (No.~141, test split). Both reference cells contain two Ti and four O atoms. We used pymatgen's \texttt{StructureMatcher} with primitive-cell reduction and volume scaling enabled and supercell matching disabled.\ucite{pymatgen} The lattice, normalized site, and angular tolerances were 0.2, 0.3, and $5^\circ$, respectively. We compared each candidate with both references. A phase assignment required a match to exactly one reference and a resolved comparison to the other.

Crystalite, DiffCSP, and CrysBFN produced 40, 31, and 37 rutile matches, respectively (Table~\ref{tab:tio2}). DiffCSP also produced four anatase matches, with the first at attempt four. All comparisons were resolved, and no candidate matched both references. Eight candidates matched neither reference.

\medskip
\noindent\begin{minipage}{\linewidth}
\small
\refstepcounter{table}\label{tab:tio2}
\noindent\textbf{Table~\thetable.} Phase matches among 40 Ti$_2$O$_4$ candidates per configuration. Parentheses give the one-based position of the first match.\par\smallskip
\centering
\begin{tabular}{@{}lrrr@{}}
\toprule
Model & Rutile & Anatase & Neither \\
\midrule
Crystalite & 40 (1) & 0 & 0 \\
DiffCSP & 31 (1) & 4 (4) & 5 \\
CrysBFN & 37 (1) & 0 & 3 \\
\bottomrule
\end{tabular}
\end{minipage}\par\medskip

\begin{figure*}[t]
\centering
\includegraphics[width=\linewidth]{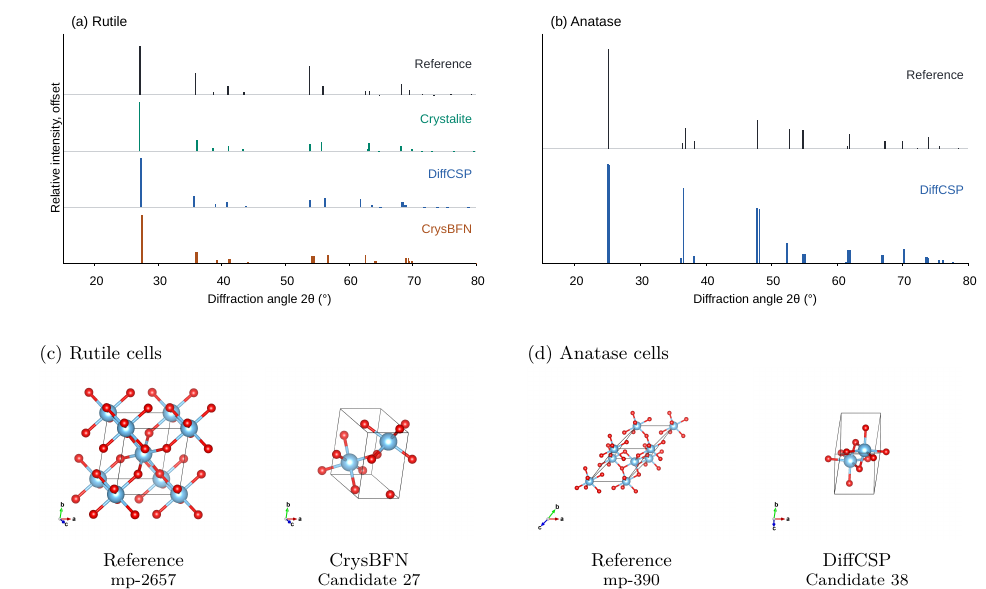}\par\smallskip
\refstepcounter{figure}\label{fig:tio2}
\raggedright\footnotesize\textbf{Fig.~\thefigure.} (a), (b) Simulated Cu K$\alpha$ powder diffraction patterns for the references and the closest candidate for each model that recovered the phase. Intensities are normalized separately and offset vertically. (c), (d) Reference crystal cells and the closest candidate for each phase across the three models (CrysBFN for rutile and DiffCSP for anatase). The reference views include periodic images at the cell boundaries. The candidates are shown in their as-generated six-atom cells before symmetry standardization. Ti is blue and O is red. The cells were rendered in VESTA.\ucite{vesta}
\end{figure*}

For each model and recovered phase, we selected the candidate with the smallest normalized root-mean-square site displacement relative to its reference. The selected rutile candidates have normalized displacements of 0.00294, 0.00211, and 0.00194 for Crystalite, DiffCSP, and CrysBFN, respectively. The selected anatase candidate from DiffCSP has a normalized displacement of 0.0174. We computed Cu K$\alpha$ powder diffraction patterns from the selected candidates and reference structures over $2\theta=15^\circ$--$80^\circ$ with pymatgen's \texttt{XRDCalculator}\ucite{pymatgen} (Fig.~\ref{fig:tio2}).

We verified that all 120 attempts link to their exported CIFs and phase-comparison records. Each manifest records the request checksum, the configured source revision, and the hashes of the model assets. The counts can be reconstructed from the saved candidates and both reference cells with the stated matching settings.

\subsection{Atom-count-controlled de novo generation}

We prepared a custom dataset with target cell sizes of 8, 12, and 16 atoms and supplied it to the MP-20 DNG configurations of DiffCSP and CrystalFlow.\ucite{diffcsp,crystalflow} Both accept a target atom count and generate the composition. The example below records these inputs as a list of cases. The omitted count for the third case exercises the dataset fallback rule.

\begin{samepage}
\begin{footnotesize}
\begin{verbatim}
import invdestool as idt

cases = [
    {"id": "size-8", "num_atoms": 8,
     "num_samples": 12},
    {"id": "size-12", "num_atoms": 12,
     "num_samples": 8},
    {"id": "size-16", "num_atoms": 16},
]
models = ("dng_diffcsp_mp20",
          "dng_crystalflow_mp20")
for model in models:
    plan = idt.run(model, cases, batch_size=8,
                   seed=1020, dry_run=True)
    print(plan["sample_num_samples"],
          plan["planned_batches"])
\end{verbatim}
\end{footnotesize}
\end{samepage}

Dry runs using InvDesTool resolved the same allocation for both backends, with 32 attempts in four batches per configuration. We executed both plans with seed \texttt{1020} and the default sampling parameters. Every attempt exported a CIF with the requested atom count (Table~\ref{tab:dng}). The case identifiers link the exported structures to the three budgets in the shared input.

\medskip
\noindent\begin{minipage}{\linewidth}
\small
\refstepcounter{table}\label{tab:dng}
\noindent\textbf{Table~\thetable.} Planned attempts and CIF exports for the two MP-20 DNG configurations. The 16-atom case inherits the largest explicit budget.\par\smallskip
\centering
\begin{tabular}{@{}lrrr@{}}
\toprule
Atoms per cell & Planned & DiffCSP & CrystalFlow \\
\midrule
8 & 12 & 12 & 12 \\
12 & 8 & 8 & 8 \\
16 & 12 & 12 & 12 \\
\midrule
Total & 32 & 32 & 32 \\
\bottomrule
\end{tabular}
\end{minipage}\par\medskip

Each library contained 32 distinct reduced formulas. We assigned symmetry to the as-generated CIFs with pymatgen's \texttt{SpacegroupAnalyzer}, using a distance tolerance of $0.1$~\AA\ and an angle tolerance of $5^\circ$.\ucite{pymatgen} DiffCSP candidates spanned six crystal systems, with 14 triclinic, eight orthorhombic, five monoclinic, two hexagonal, two tetragonal, and one trigonal structure. CrystalFlow yielded 28 triclinic and four monoclinic structures. These counts describe the two libraries generated from the specified budgets and seed.

\subsection{Pressure-conditioned SiO$_2$ generation}

We used the MP60--CALYPSO checkpoint of Cond-CDVAE to generate SiO$_2$ candidates conditioned on external pressure.\ucite{condcdvae} With InvDesTool, we supplied the same nine-atom composition, Si$_3$O$_6$, in two runs and set \texttt{pressure\_GPa} to 0 and 50, respectively. Each run requested eight candidates in one batch with seed \texttt{1020}. We used 25 Langevin updates per noise level for this example. The backend recorded the supplied and normalized pressures for each candidate.

Both runs exported eight CIFs with the requested composition. The median volume per atom in the as-generated cells was $11.05$~\AA$^3$ at 0~GPa (range $10.02$--$13.25$~\AA$^3$) and $7.80$~\AA$^3$ at 50~GPa (range $7.22$--$8.07$~\AA$^3$). The 50~GPa candidate had a smaller volume per atom at each of the eight corresponding positions in the two batches. This comparison measures the response of the generated geometries to the pressure input. Equilibrium phases and their stability at each pressure would require enthalpy calculations on relaxed structures.

\section{Discussion and Conclusion}

InvDesTool records what the researcher specifies and what the model generates. In the TiO$_2$ case, the input fixes the composition. In atom-count-controlled DNG, the input fixes the cell size and the model generates the composition. The SiO$_2$ case adds pressure as an explicit physical input at fixed composition. The 50~GPa run produced a smaller volume per atom at all eight corresponding candidate positions than the 0~GPa run. The same interface records these inputs and preserves the original candidate budget when generation or conversion fails.

The TiO$_2$ results quantify recovery of two calculated reference structures under the specified matching tolerances. Energetic stability and synthesis feasibility would require additional calculations or measurements. A broader model comparison would use more compositions and seeds under a defined evaluation protocol. The contribution demonstrated here is the ability to express a shared generation task, execute it with the selected pretrained models, and apply a common analysis while retaining the run information needed to inspect each result. The upstream entries also make selected feedback and optimization workflows accessible from the same toolkit.

\section*{Software and Data Availability}

InvDesTool is available at \url{https://pypi.org/project/InvDesTool/}. The source and documentation are available at \url{https://github.com/WD928/InvDesTool}. The toolkit code is distributed under the MIT License. The bundled demonstration data derived from JARVIS-DFT are distributed under CC BY 4.0. Model cards provide locations for upstream code and checkpoints.
We welcome suggestions for publicly available crystal generators and inverse-design workflows omitted from the catalog. Readers can submit them through the GitHub repository's issue tracker.

\section*{Acknowledgments}

This work was supported by the National Natural Science Foundation of China
(Grant Nos.~62476278 and 11934020), the Beijing Natural Science Foundation
(Grant Nos.~Z250005 and Z260002), and the National Key R\&D Program of China
(Grant No.~2024YFA1408601). Computational resources were provided by the
Physical Laboratory of High Performance Computing at Renmin University of
China. We thank Zhi-Fu Yuan for using InvDesTool and providing feedback and
suggestions for improvement.

\end{multicols}

\clearpage
\begingroup
\newcommand{\cli}[1]{\texttt{#1}}
\newcommand{\catalogentry}[4]{%
  \par\medskip\Needspace{5\baselineskip}%
  \noindent\textbf{#1}\enspace (#2, #3).\ \ignorespaces#4\par}
\renewcommand{\refname}{Supplemental References}
\begin{center}
  {\Large\bfseries Supplemental Material\par}
  \smallskip
  {\large InvDesTool: A Toolkit for Inverse Design of Inorganic Crystals\par}
  \medskip
  Xin-De Wang, Ze-Feng Gao, and Zhong-Yi Lu
\end{center}

\section*{Entries in Table 1}

The entries follow the order of Table~1 in the main article. Each numerical pair counts the registered configurations for crystal structure prediction (CSP) and de novo generation (DNG), in that order. A configuration fixes a task and a particular checkpoint or model variant. A zero denotes zero registered configurations for that task. A dash denotes an entry launched through \cli{upstream-run}, outside the numerical count. L and M refer to the recommended \cli{legacy-cu121} and \cli{modern-cu126} profiles, M$^{*}$ indicates the JAX/Haiku case, E denotes a user-managed environment with a dependency list, and U indicates that the entry uses the original project's environment.

For registered configurations, use \cli{invdestool generate} with a model ID. A CSP request typically supplies the elemental counts for a candidate cell with \cli{--formula}. A DNG request can supply an atom count with \cli{--num-atoms} when the selected configuration accepts it. For entries launched through \cli{upstream-run}, provide the original project's checkout and compatible Python interpreter. Use \cli{invdestool info MODEL} or \cli{invdestool upstream-info ENTRY} for the exact input fields and asset paths. Use \cli{invdestool envs --model MODEL} to inspect the recommended dependencies and \cli{invdestool doctor MODEL --runtime} to check the selected interpreter for missing packages and version conflicts. For E entries, use \cli{--model-path} to specify local weights and \cli{--source-path} where a source checkout is required. Linked family names lead to the corresponding project or released assets.

\subsection*{Crystal generators}

\catalogentry{Chemeleon}{2/2}{M}{%
The diffusion model has one CSP configuration and one DNG configuration for each of MP-20 and Alex-MP20. In CSP, the user specifies the composition. In DNG, the user specifies the number of atoms and the model generates the composition. \cite{supp-chemeleon}}

\catalogentry{Con-CDVAE}{3/3}{L}{%
The property-conditioned diffusion variational autoencoder has \emph{default}, \emph{full}, and \emph{less} MP-20 variants, each registered for CSP and DNG. All require a formation-energy target, and the variants differ in how they use cell size, band gap, energy above the convex hull, space group, and crystal system. The CSP configurations take an explicit composition, and the DNG configurations take a target atom count. \cite{supp-concdvae}}

\catalogentry{Cond-CDVAE}{2/0}{L}{%
The diffusion variational autoencoder has two pressure-conditioned CSP configurations. Both \cli{cond\_mp20} and \cli{cond\_mp60\_calypso} require a composition and a pressure supplied as \cli{pressure\_GPa}. The SiO$_2$ example in the article uses the MP60--CALYPSO checkpoint. \cite{supp-condcdvae}}

\catalogentry{CrysBFN}{1/0}{L}{%
The periodic Bayesian flow is registered for composition-based CSP with the MP-20 checkpoint. Keep the authors' EMA checkpoint and its matching hyperparameter file together in the model directory. \cite{supp-crysbfn}}

\catalogentry{CrystalDiT}{0/1}{M}{%
The MP-20 diffusion transformer samples structures unconditionally. The user sets the candidate budget, and the model determines both the composition and the number of atoms, with at most 20 atom slots. \cite{supp-crystaldit}}

\catalogentry{CrystalFlow}{1/1}{L}{%
The flow-matching model has one MP-20 configuration per task. The CSP configuration takes elemental counts, whereas the DNG configuration takes a target number of atoms and samples the elemental identities. \cite{supp-crystalflow}}

\catalogentry{CrystalFlow + TFMat}{1/0}{E}{%
Use \cli{tfmat} for individual requests. The following options refer to the original project. 
TFMat adds text conditioning to CrystalFlow. \cli{tfmat-csp} uses an extracted Perov-5, Carbon-24, or MP-20 CSP bundle with a dataset CSV and corresponding text embeddings. \cli{tfmat-dng} takes a text prompt and uses the released MP-20 DNG bundle with a local MatSciBERT model and tokenizer. \cite{supp-crystalflow,supp-tfmat}}

\catalogentry{CrystalFormer}{1/0}{M$^{*}$}{%
The symmetry-aware autoregressive transformer performs CSP with an Alex20s checkpoint and runs with JAX and Haiku. Its sampler receives a reduced formula and may return a cell containing a different number of formula units from the input. \cite{supp-crystalformer,supp-crystalformercsp}}

\catalogentry{Crystalite}{2/0}{M}{%
The diffusion transformer has separate MP-20 and MPTS-52 CSP configurations. Both take the composition as input. Selecting a model ID chooses the corresponding dataset checkpoint. \cite{supp-crystalite}}

\catalogentry{CrystaLLM}{1/0}{L}{%
The autoregressive language model generates crystallographic information files as text. InvDesTool registers the MP-20 CSP checkpoint and uses the supplied composition to construct the generation prompt. \cite{supp-crystallm}}

\catalogentry{DAO-G}{6/0}{L}{%
For each of MP-20 and MPTS-52, the diffusion generator has one unguided CSP configuration and two guided configurations that use the standard or deduplicated DAO-P energy predictor. All six take a composition. For guided generation, the local asset directory must contain both the DAO-G generator and the matching DAO-P weights. \cite{supp-dao}}

\catalogentry{DiffCSP}{2/3}{L}{%
The equivariant diffusion model has CSP checkpoints for MP-20 and Carbon-24, and DNG checkpoints for MP-20, Carbon-24, and Perov-5. The CSP adapter takes a composition, and the DNG adapter takes an atom count. The Carbon-24 and Perov-5 checkpoints target the respective material classes represented by their training data. \cite{supp-diffcsp}}

\catalogentry{EquiCSP}{2/0}{L}{%
The equivariant diffusion model has MP-20 and MPTS-52 CSP configurations. Both take a composition, and the choice of model ID determines which dataset checkpoint is loaded. \cite{supp-equicsp}}

\catalogentry{GemsDiff}{1/0}{L}{%
The vector-field-oriented diffusion model takes a composition for CSP. Its registered configuration uses the checkpoint trained on the authors' Materials Project dataset. \cite{supp-gemsdiff}}

\catalogentry{InvDesFlow-AL}{3/1}{L}{%
The three CSP configurations use MP-20, MPTS-52, and Perov-5 checkpoints and take a composition. The DNG configuration takes the target atom count and uses the separately released pretrained generation checkpoint. Users download the chosen file from the authors' release, pass it through \cli{--model-path}, and point \cli{--source-path} to a compatible DiffCSP implementation. \cite{supp-invdesflowal}
\href{https://zenodo.org/records/15469341}{Released checkpoints.}}

\catalogentry{Mat2Seq}{1/0}{L}{%
Mat2Seq tokenizes crystalline structures for autoregressive prediction at fixed composition. The registered configuration uses the authors' large-corpus checkpoint with the tokenizer recovered for this adapter. \cite{supp-mat2seq}}

\catalogentry{MatterGen}{0/9}{M}{%
The nine DNG configurations comprise two base checkpoints and seven fine-tuned variants released for targets involving chemical system, energy above the hull, band gap, magnetic density, supply risk, bulk modulus, or space group. Users choose the checkpoint by model ID and supply an atom count. The adapter sends an empty property-condition dictionary to the sampler. \cite{supp-mattergen}}

\catalogentry{MatterGen + CrystalREPA}{0/1}{E}{%
Use \cli{crystalrepa} for individual requests. The following options refer to the original project. 
\cli{crystalrepa} runs a released MatterGen variant trained with representation alignment to an interatomic-potential teacher. The user supplies the MP-20 model directory with the checkpoint and its configuration and sets the batch size and number of batches. \cite{supp-mattergen,supp-crystalrepa}}

\catalogentry{OMatG}{1/11}{M}{%
The MP-20 stochastic-interpolant models include one CSP configuration that takes a composition and eleven DNG configurations that take an atom count. The DNG choices correspond to released combinations of interpolant or schedule and an ODE or SDE sampling formulation. \cite{supp-omatg}}

\catalogentry{Orbitol}{0/1}{E}{%
Use \cli{orbitol} for individual requests. The following options refer to the original project. 
The model uses space-group and Wyckoff-orbit information in DNG. \cli{orbitol} takes the requested candidate count, the released MP-20 checkpoint, and the directory containing the prepared Wyckoff-orbit assets. \cite{supp-orbitol}}

\catalogentry{PLaID++}{0/1}{E}{%
Use \cli{plaid\_pp} for individual requests. The following options refer to the original project. 
The language-model-based generator supports DNG with optional property conditions. \cli{plaid-pp} takes the candidate count and the released language-model checkpoint. A local Qwen model and tokenizer can be supplied, and property conditions are forwarded using the original sampler's arguments. \cite{supp-plaidpp}}

\catalogentry{uFlowCSP}{1/0}{L}{%
The mean-flow model performs composition-based CSP using a single MP-20 benchmark checkpoint. The user supplies the number of atoms of each element in the candidate cell. \cite{supp-uflowcsp}}

\catalogentry{Uni-3DAR}{1/0}{M}{%
The autoregressive 3D model is registered for CSP using the MP-20 checkpoint and a supplied composition. Its runtime also requires the authors' Uni-Core extension. \cite{supp-uni3dar}}

\catalogentry{\href{https://github.com/jiaor17/DiffCSP-PP}{DiffCSP++}}{0/1}{E}{Use \cli{diffcsp\_pp}. MP-20 training cells supply symmetry templates for the diffusion sampler. \cite{supp-diffpp}}

\catalogentry{\href{https://huggingface.co/unigenx/UniGenX}{UniGenX}}{1/0}{E}{Use \cli{unigenx}. The CSP adapter converts the specified atom counts into a list of sites for the MP-20 checkpoint. \cite{supp-unigenx}}

\catalogentry{\href{https://zenodo.org/records/14948252}{CrystalGRW}}{0/1}{E}{Use \cli{crystalgrw}. The sampler draws periodic structures using the released random-walk model. \cite{supp-crystalgrw}}

\catalogentry{\href{https://github.com/rees-c/sgequidiff}{SGEquiDiff}}{0/1}{E}{Use \cli{sgequidiff}. The adapter uses the released symmetry-aware diffusion checkpoint for unconstrained composition sampling. \cite{supp-sgequidiff}}

\catalogentry{\href{https://github.com/omri1348/SGFM}{SGFM}}{0/1}{E}{Use \cli{sgfm}. The sampler uses symmetry information preprocessed from the MP-20 training split. \cite{supp-sgfm}}

\catalogentry{\href{https://huggingface.co/gf-gonzalez/OPAL-CSP}{OPAL-CSP}}{1/0}{E}{Use \cli{opal\_csp}. The adapter prepares the requested cell composition for the OPAL-CSP sampler and requires its compatible FairChem implementation. \cite{supp-opal}}

\catalogentry{\href{https://huggingface.co/CrystalReasoner/Qwen2.5-3B-CrysReas}{CrystalReasoner}}{1/0}{E}{Use \cli{crystalreasoner}. The adapter supplies a composition to the language model and checks the returned structure against the request. \cite{supp-reasoner}}

\catalogentry{\href{https://github.com/andrey-okhotin/miad}{MiAD}}{0/1}{E}{Use \cli{miad}. The sampler uses the released model bundle to produce cells without a prescribed composition. \cite{supp-miad}}

\catalogentry{\href{https://huggingface.co/c-bone/CrystaLLM-pi_mp_20_base}{CrystaLLM-$\pi$}}{1/1}{E}{Use \cli{crystallm\_pi\_csp} and \cli{crystallm\_pi\_dng}. The CSP and DNG identifiers select composition-constrained and free sampling, respectively. \cite{supp-crystalpi}}

\catalogentry{\href{https://huggingface.co/LearningMatter/AtomisticLanguageModels}{ALM}}{0/1}{E}{Use \cli{alm}. The adapter converts generated atomistic sequences into periodic structures where possible. \cite{supp-alm}}

\catalogentry{\href{https://huggingface.co/SymmetryAdvantage/WyFormer-LeMat}{WyFormer}}{0/1}{E}{Use \cli{wyformer}. The output specifies a space group, species and Wyckoff sites. Full cell geometry requires additional decoding. \cite{supp-wyformer}}

\catalogentry{\href{https://huggingface.co/Zatom-AI/Zatom-1}{Zatom-1}}{0/1}{E}{Use \cli{zatom\_1}. The adapter exports periodic structures from the first Zatom model. \cite{supp-zatomone}}

\catalogentry{\href{https://huggingface.co/Zatom-AI/Zatom-2}{Zatom-2}}{0/1}{E}{Use \cli{zatom\_2}. The adapter reads the second model's compressed output and converts complete cells to CIF. \cite{supp-zatomtwo}}

\catalogentry{\href{https://huggingface.co/m3rg-iitd/llamat-2-cif}{LLaMat-2-CIF}}{0/1}{E}{Use \cli{llamat\_2\_cif}. The language model samples crystallographic text with the LLaMat-2 checkpoint. \cite{supp-llamat}}

\catalogentry{\href{https://huggingface.co/m3rg-iitd/llamat-3-cif}{LLaMat-3-CIF}}{0/1}{E}{Use \cli{llamat\_3\_cif}. This variant uses the LLaMat-3 checkpoint. A generated string must pass structural parsing before export. \cite{supp-llamat}}

\catalogentry{\href{https://huggingface.co/paprakash/OMatGRPO}{OMatGRPO}}{0/1}{E}{Use \cli{omatgrpo}. The adapter samples from the released policy without running the training procedure. \cite{supp-omatgrpo}}

\catalogentry{\href{https://huggingface.co/truptimohanty/CrysText}{CrysText}}{1/0}{E}{Use \cli{crystext}. The request includes both a composition and a space-group number. The returned composition is checked against the requested cell. \cite{supp-crystext}}

\catalogentry{\href{https://huggingface.co/xiaohang07/MatterGPT}{MatterGPT}}{0/1}{E}{Use \cli{mattergpt}. The demonstration uses formation energy and band gap settings of $-1$ and 2, respectively. The returned SLICES string requires decoding. \cite{supp-mattergpt}}

\catalogentry{\href{https://huggingface.co/datasets/liun-online/Crys_JEPA}{Crys-JEPA}}{0/1}{E}{Use \cli{crys\_jepa}. The adapter uses the released Crys-JEPA model assets to sample cells without fixed elemental counts. \cite{supp-crysjepa}}

\catalogentry{\href{https://github.com/SouravMal/DiffCrysGen}{DiffCrysGen}}{0/1}{E}{Use \cli{diffcrysgen}. The sampler draws compositions and periodic geometries from the released diffusion model. \cite{supp-diffcrysgen}}

\catalogentry{\href{https://github.com/nmdl-mizo/mattergen-e-}{MatterGen-E}}{0/1}{E}{Use \cli{mattergen\_e}. This entry selects the MatterGen-E implementation with its own weights and configuration. \cite{supp-mattergene}}

\catalogentry{\href{https://huggingface.co/chaitjo/all-atom-diffusion-transformer}{ADiT}}{0/1}{E}{Use \cli{adit}. The adapter samples periodic crystals using the all-atom diffusion transformer checkpoint. \cite{supp-adit}}

\catalogentry{\href{https://huggingface.co/dnllvy/symmcd}{SymmCD}}{0/1}{E}{Use \cli{symmcd}. The sampler generates cells with explicit crystallographic symmetry information. \cite{supp-symmcd}}

\catalogentry{\href{https://github.com/Adhithyan8/essflow}{FlowMM}}{0/1}{E}{Use \cli{flowmm\_community}. The adapter uses a community checkpoint. Its provenance should be recorded separately from that of the original FlowMM implementation. \cite{supp-flowmm}}

\catalogentry{Chemeleon2}{0/1}{E}{Use \cli{chemeleon2}. The generator samples cells with a latent diffusion model and its paired decoder. Reward optimization is a separate workflow. \cite{supp-chemeleon2}}

\catalogentry{MatInvent}{0/1}{E}{Use \cli{matinvent}. This entry samples cells through the project backend. The property optimization workflow is listed separately. \cite{supp-matinvent}}

\Needspace{8\baselineskip}
\subsection*{Inverse-design workflows}

\catalogentry{Chemeleon2}{---}{U}{%
The project combines latent diffusion with reward-guided optimization. \cli{chemeleon2-dng} samples with a selected atom-count distribution, and \cli{chemeleon2} launches the reward-guided workflow. Both use a matching latent-diffusion and autoencoder checkpoint pair for MP-20 or Alex-MP20. \cite{supp-chemeleon2}}

\catalogentry{CrystalFormer-RL}{---}{U}{%
The workflow applies reinforcement learning to CrystalFormer using an energy-based reward. \cli{crystalformer-rl} requires a CrystalFormer checkpoint, reference convex-hull data, and an interatomic potential. For CSP, the composition is forwarded to the original workflow. \cite{supp-crystalformerrl}}

\catalogentry{InvDesFlow}{---}{U}{%
The workflow uses a DiffCSP generator to propose crystals for a preset atom-count distribution and a user-specified candidate budget. \cli{invdesflow} takes the DiffCSP generation bundle, the MEGNet formation-energy model, and the ALIGNN critical-temperature model. The workflow exports candidate CIFs and associated property predictions. \cite{supp-invdesflow}}

\catalogentry{MatAgent}{---}{U}{%
The workflow iteratively proposes compositions, generates structures, and evaluates a target property. \cli{matagent} takes a dataset of starting compositions, a target value, and the iteration budget. The user supplies the model assets and credentials for an OpenAI-compatible endpoint through environment settings. \cite{supp-matagent}}

\catalogentry{matgen-BO}{---}{U}{%
The workflow uses surrogate-guided optimization to steer crystal generation. \cli{matgen-bo} takes a closed-loop configuration that points to the generator checkpoint and the assets used to evaluate the objective. \cite{supp-matgenbo}}

\catalogentry{MatInvent}{---}{U}{%
The workflow optimizes a MatterGen or DiffCSP generator with single- or multi-property rewards. With \cli{matinvent}, users can point to a locally downloaded generator bundle and filter reference data, and provide any additional assets required by the selected reward. \cite{supp-matinvent}}

\catalogentry{OMatG-IRL}{---}{U}{%
The workflow applies reward-guided optimization to OMatG for CSP or DNG. \cli{omatg-irl} takes the base OMatG checkpoint, the generation configuration, and the reinforcement-learning configuration that defines the optimization run. \cite{supp-omatgirl}}

\endgroup
\end{document}